\documentclass{jpp}
\usepackage{graphicx}

\graphicspath{{./}{figures/}}

\usepackage[utf8]{inputenc}
\usepackage[T1]{fontenc}
\usepackage{amsmath}
\usepackage{amssymb}
\usepackage{dsfont}

\newcommand{\Lagr}{\mathcal{L}}
\usepackage{unicode}

\renewcommand\Im{\mbox{$\mathrm{Im}$}}

\newcommand{\vpar}{\ensuremath{v_{\parallel}}}
\newcommand{\vperp}{\ensuremath{v_{\perp}}}

\providecommand\bnabla{\boldsymbol{\nabla}}
\providecommand\bkappa{\boldsymbol{\kappa}}
\providecommand\bnabla{\boldsymbol{\nabla}}

\def \al {\mbox{$\alpha$}}

\newcommand{\kpar}{\ensuremath{k_{\parallel}}}

\newcommand{\Lpar}{\ensuremath{L_{\parallel}}}
\newcommand{\lp}{\ensuremath{\ell^{\prime}}}

\newcommand{\kperp}{\ensuremath{k_{\perp}}}

\def \vth {\mbox{$v_{\mathrm{T}}$}}
\def \vp {\mbox{$\varphi$}}

\renewcommand{\l}{\ensuremath{\ell}}

\renewcommand \o {\ensuremath{\omega}}

\def \os {\mbox{$\omega_*$}}

\def \ost {\mbox{$\widetilde{\omega}_*$}}

\def \od {\mbox{$\omega_d$}}

\def \odt {\mbox{$\widetilde{\omega}_d$}}

\def \kal {\mbox{$k_{\alpha}$}}

\def \Reff {\mbox{$R_{\mathrm{eff}}$}}

\usepackage{xcolor}
\usepackage{pagecolor}
\usepackage{lipsum}  

\shorttitle{ITG transport modeling for tokamaks}
\shortauthor{G. T. Roberg-Clark et al.}

\title{Geometry-based model for thresholds, growth rates, and heat flux of localized ITG modes in tokamaks}

\author{G. T. Roberg-Clark \aff{1} 
}

\affiliation{\aff{1}Max-Planck-Institut F\"ur Plasmaphysik, D-17491, Greifswald, Germany}

\begin{document}

\maketitle

\begin{abstract}

Inspired by recent work studying transport in tokamaks and stellarators, we construct a phenomenological model for ion temperature gradient (ITG) heat fluxes from nonlinear gyrokinetic simulations, which supposes a linear scaling with the temperature gradient ratio $a/L_{T}$, with $a$ the minor radius and $L_{T}$ the temperature gradient scale length. It is argued that the often-invoked scaling from critical balance theories - that the turbulence outer scale wavenumber decreases in tandem with the temperature gradient length scale - could also be linked to enforcing nonlinear marginal stability relative to the nonlinear threshold in a time-averaged sense. The model nonlinear threshold is composed of terms inferred from linear and nonlinear simulations, for which the terms are products of field-line averages of well-known metrics that appear in the gyrokinetic equation. Using Miller tokamak equilibria, we scan in safety factor $q$, major radius $R_{maj}$, and shear $\hat{s}$ to produce a small data set to fit the model. Field-line averages use a guess for the electrostatic potential variation along the field line, centered on locations of ``bad'' magnetic curvature and modulated by magnetic shear. Given that the linear and nonlinear thresholds, growth rates, and nonlinear stiffness are evaluated independently, the estimates from the model can be improved over time via comparison with larger data sets. Ideally, the model could be used as a framework for transport studies, comparison with experiments, turbulence optimization, or inspiration for quasilinear modeling.

\end{abstract}

\section{Introduction}

It has been known for decades that electrostatic ion-scale microinstabilities such as the ITG mode are likely responsible for high levels of transport in magnetic confinement fusion devices. Indeed, experimental results from tokamaks \citep{Ejima1982} and early stellarators such as W7-AS \citep{Hirsch2008} identified such turbulence as a key loss channel at least as early as the 1980s. While the need for a comprehensive theory of transport is clear, the complexity of the governing gyrokinetic equation, which contains resonant parallel transit and curvature drift effects, remains a significant obstacle.  Analytic calculations of nonlinear transport levels and/or threshold ( ``critical'') gradients for the ITG instability have remained elusive outside of specific limits such as the purely toroidal \citep{Terry1982,Biglari1989a,Romanelli1989,Terry2021, Mackenbach2025} [no parallel streaming] or purely slab \citep{Hahm1989a,Costello2025a} [no toroidal curvature] ITG mode, although both effects are included in the local calculations of \cite{Ivanov2023} and in the model geometry of \cite{Rodriguez2025}, for instance. Much work has also been done to bridge the gap between the two limits by adding weak parallel transit effects, see e.g. \citep{Connor1980,Antonsen1980,Plunk2014a,Morren2026}. In reality, both parallel and toroidal effects may play an order-unity role in setting the thresholds and levels of transport 
\citep{Biglari1989a,Jenko2002a,Baumgaertel2013}, which complicates the goal of creating a complete mathematical theory. To add to this, the nonlinear saturation of ITG turbulence is not fully understood, with several types of theories, such as zonal flow damping \citep{Rosenbluth1998,Chen2000,Rogers2000,Dimits2000,Diamond2005,Hallenbert2021,Ivanov2022,Acton2026}, coupling to damped modes \citep{Pueschel2016a,Hegna2018}, and toroidal secondary modes (TSMs) \citep{Nies2026} providing different descriptions of the processes involved, though some works invoke two or more of the processes simultaneously \citep{Terry2021,Pueschel2021}. Which description is most relevant may depend heavily on the particular magnetic geometry and on whether the system is close to marginality or more strongly driven.

The recent work by \cite{Nies2026} significantly clarified the picture of nonlinearly saturated ITG turbulence above the threshold by noticing that, for cyclone-base-case (CBC) tokamaks, the heat flux appeared to scale linearly with the ratio of the nonlinear parallel correlation length $L^{\text{corr}}_{\parallel}/L_{T}$ to the driving temperature gradient length scale $L_{T}$. These results were in contrast to previous assumptions that heat flux grew as $(1/L_{T})^{3}$, based off of critical balance arguments \citep{Barnes2011} and trying to fit the more gentle increase of heat fluxes near marginality. \cite{Nies2026} also identified the importance of the radial particle drift in the saturated system, ordering it as similar in size to the other terms in the critical balance scaling and demonstrating the importance of the TSM in saturation. \cite{adkins2026} showed in addition that, for ETG turbulence in tokamaks, the previously-expected cubic scaling was present, and concluded that either linear or cubic scaling with $1/L_{T}$ may be relevant depending on the relative degree of anisotropy of the fluctuations between the radial and binormal directions.

Rather than attempting a mathematical theory for thresholds and transport, we instead construct a simple phenomenological model that would have similar use to an experimental, empirical scaling law with some level of predictive power for general toroidal geometry. The work of \cite{Nies2026} motivates us to write down a model for ITG turbulence of the form
\begin{equation}
  M_{Q} = \frac{\Delta Q}{\Delta \frac{a}{L_{T}}} \left(\frac{a}{L_{T}}-\frac{a}{L_{Tc}} \right) \Theta \left(\frac{a}{L_{T}}-\frac{a}{L_{Tc}} \right) \label{eqn:initialQ},
\end{equation}
with the stiffness $\Delta Q/ \Delta (a/L_{T})$ and the critical gradient $a/L_{Tc}$ estimated from the magnetic equilibrium. Such a model, if proven accurate, could be used for optimization of tokamaks and stellarators as well as rapid global transport modeling without the need for gyrokinetic simulations. It would also be informed by direct understanding of the gyrokinetic system and what factors are most important in determining the thresholds and stiffness, which presumably can be generalized to other types of electrostatic and electromagnetic turbulence. Given recent data analysis of stellarator gyrokinetic simulations \citep{Landreman2025}, it is also known that some geometric factors are, on average, more correlated with heat fluxes, and this information could be used to guide the model. 

In fact, models of the form \ref{eqn:initialQ} have already been explored in the 1990s. The IFS-PPPL model \citep{Kotschenreuther1995,Dorland1996} and its extension to other types of turbulence \citep{Waltz1997} use gyrokinetic simulations to model transport using large-scale equilibrium parameters such as the major radius and safety factor as input, which was shown to capture trends in real experiments such as TFTR. We would like to generalize these notions by inferring the most important parameters directly from magnetic field-line geometry, regardless of whether the field is that of a tokamak or a stellarator. As we will soon show, such a model involves the prediction of the linear and nonlinear ITG thresholds, the linear ITG mode growth rate, and the slope of the predicted linear heat flux above the nonlinear critical gradient.

In section \ref{sec:sims}, we present the linear electrostatic gyrokinetic equation with definitions. Then, a small number of nonlinear gyrokinetic tokamak simulations are related to the picture outlined by expression \ref{eqn:initialQ}. We argue that the system in nonlinear saturation can be described via nonlinear marginal stability. Section 3 focuses on defining a field-line averaging procedure and modeling linear properties such as the critical gradient and peak growth rates, and section 4 outlines the nonlinear critical gradient and heat flux models. Section 5 concludes with discussion of the results and how they relate to some existing scalings in the literature, as well as caveats of the model.

\section{Understanding ITG modes near and above the critical gradient} \label{sec:sims}

\subsection{Linear gyrokinetic equation} \label{sec:ITG}

The standard gyrokinetic system of equations \citep{Brizard2007} are used to describe electrostatic fluctuations destabilized along a thin flux tube tracing a magnetic field line. The ballooning transform \citep{Dewar1983a,Connor1978} is used to separate out the fast perpendicular (to the magnetic field) scale from the slow parallel scale. We use the field following (Clebsch) representation for the magnetic field, $\mathbf{B}=\bnabla \psi \times \bnabla \al$, where $\psi$ is a flux surface label and $\alpha$ labels the magnetic field line on the surface. The perpendicular wave vector is expressed as $\mathbf{k_{\perp}} = k_{\alpha} \bnabla \alpha + k_{\psi} \bnabla \psi$, where $k_{\alpha}$ and $k_{\psi}$ are constants, so the variation of $\mathbf{k_{\perp}}(\ell)$ stems from that of the geometric quantities $\bnabla \alpha$ and $\bnabla \psi$, with $\l$ the field-line-following (arc length) coordinate. We assume Boltzmann-distributed (adiabatic) electrons, thus solving for the perturbed ion distribution $g_{i}(\vpar,\vperp,\l,t)$, defined to be the non-adiabatic part of $\delta f_{i}$ ($\delta f_{i}=f_{i}-f_{i0})$ with $f_{i}$ the ion distribution function and $f_{i0}$ a Maxwellian. The electrostatic potential is $\phi(\mathbf{\l})$, and $\vpar$ and $\vperp$ are the particle velocities parallel and perpendicular to the magnetic field, respectively. The linear gyrokinetic equation reads
\begin{equation}
i\vpar \frac{\partial g}{\partial \ell} + (\omega - \odt)g = \varphi J_0(\omega - \ost^{T})f_0\label{gk-eqn}
\end{equation}
where $\omega$ is the mode frequency, $\ost^{T} = (Tk_{\alpha}/q)\mathrm{d}\ln T/\mathrm{d}\psi \left(v^2/\vth^2 - 3/2\right)$ is the diamagnetic frequency, and $J_{0} = J_{0}(k_{\perp}(\l)v_{\perp}/\Omega(\l))$ is the Bessel function of zeroth order. The thermal velocity is $\vth = \sqrt{2T/m}$, the thermal ion Larmor radius is $\rho = \vth/(\Omega\sqrt{2})$, $n$ and $T$ are the background ion density and temperature, $q$ is the ion charge, $\varphi = q\phi/T$ is the normalized electrostatic potential, and $\Omega=q B/m$ is the cyclotron frequency, with $B=|\mathbf{B}|$. The magnetic drift frequency is $\odt = (1/\Omega)\mathbf{k_{\perp}} \cdot \left[ ( \mathbf{b} \times \bkappa)\vpar^2 + (1/B)(\mathbf{b} \times \bnabla B)  \vperp^2/2 \right]$, with $\bkappa = \mathbf{b} \cdot\bnabla\ \mathbf{b}$ and $\mathbf{b}=\mathbf{B}/B$. The radial coordinate is $r=a\sqrt{\psi/\psi_{edge}}$, with $a$ the minor radius corresponding to the flux surface at the edge, and $\psi_{edge}$ the toroidal flux at that location. The temperature gradient scale length is measured relative to the minor radius, $a/L_{T}=-(a/T)\mathrm{d}T/\mathrm{d}r$.

%The curvature drift is used since, at finite plasma $\beta$, it experiences a shift relative to the grad-B drift proportional to $\bnabla P/B^{2}$, with $P$ the plasma pressure and the sign of this term can make bad curvature worse. 

Finally, the gyrokinetic system is completed by quasineutrality,
\begin{equation}
\int d^3{\bf v} J_{0} g = n(1 + \tau) \varphi\label{eqn:qn},
\end{equation}
with $\tau=|q_{e}|T/(qT_{e})$, $T_{e}$ the electron temperature, and $q_{e}$ the electron charge.

\subsection{Cyclone base case}

For a generic, toroidal magnetic equilibrium, we seek a model that is agnostic to equilibrium parameters and instead computes the threshold based on local measures of gyrokinetic stability estimated from the equilibrium. Since the curvature, perpendicular wavenumber, and magnetic field strength vary along the field line, these quantities would be more easily interpreted as scalar quantities. To do this, we define an average over the field line metrics, likened to an average experienced by an ion traversing the field line as it interacts with the electrostatic potential. This requires an estimate for the structure of $\vp$, or at least a sensible weighting function, based on the geometry. 

\begin{figure}
    \centering
    \includegraphics[width=0.95\linewidth]{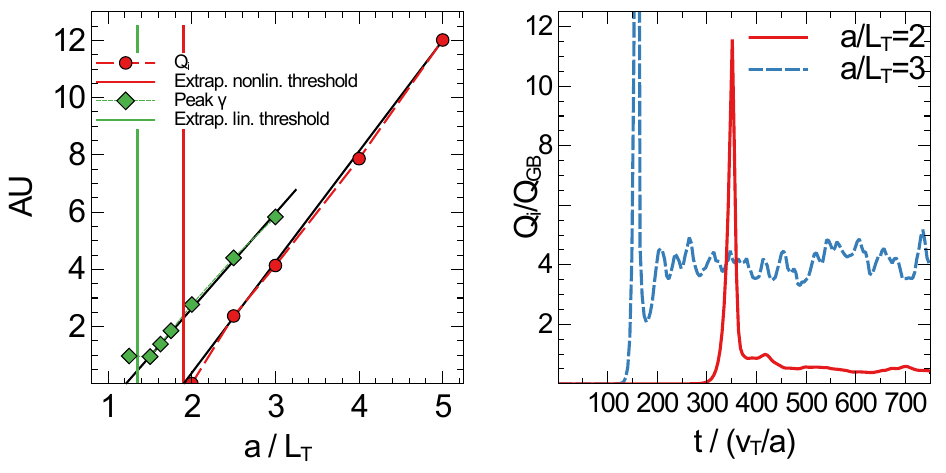}
    \caption{Linear and nonlinear ITG simulations of the CBC showing growth rates and heat fluxes in a scan over $a/L_{T}$. Left: heat fluxes and growth rates, with extrapolated thresholds for each plotted in vertical lines. Right: nonlinear heat flux as a function of time for a case near the nonlinear threshold ($a/L_{T}=2$), with strongly damped fluctuations, and further above the threshold ($a/L_{T}=3$), whose saturated state is characterized by bursty time evolution of the heat flux.} 
    \label{fig:fig-alt2-alt5-cbc}
\end{figure}

To begin, we inspect linear and nonlinear gyrokinetic simulations run with the stella code \citep{Barnes2019} for the cyclone base case (CBC) in Miller tokamak geometry with a weak density gradient ($a/L_{n}=0.3)$ and adiabatic electrons. Nonlinear simulations scanning in $a/L_{T}$ (Figure \ref{fig:fig-alt2-alt5-cbc}, left panel) reveal that the saturated ion heat flux, averaged at late time, has a roughly linear dependence on $a/L_{T}$ for all gradients, even close to marginal stability. This will not hold generally for all cases studied here, but it outlines a sought-after trend for the model - a threshold above which heat fluxes start to strongly increase in linear fashion, which can also be estimated by extrapolating from larger gradients backwards. Peak growth linear rates show a roughly linear slope above the critical gradient around $a/L_{T}=1.21$, where the focus is limited to modes with $k_{y}\rho_{i} \leq 0.75$ to avoid capturing any purely toroidal ITG modes with very short wavelengths \citep{Rodriguez2025}.

\begin{figure}
    \centering
    \includegraphics[width=0.95\linewidth]{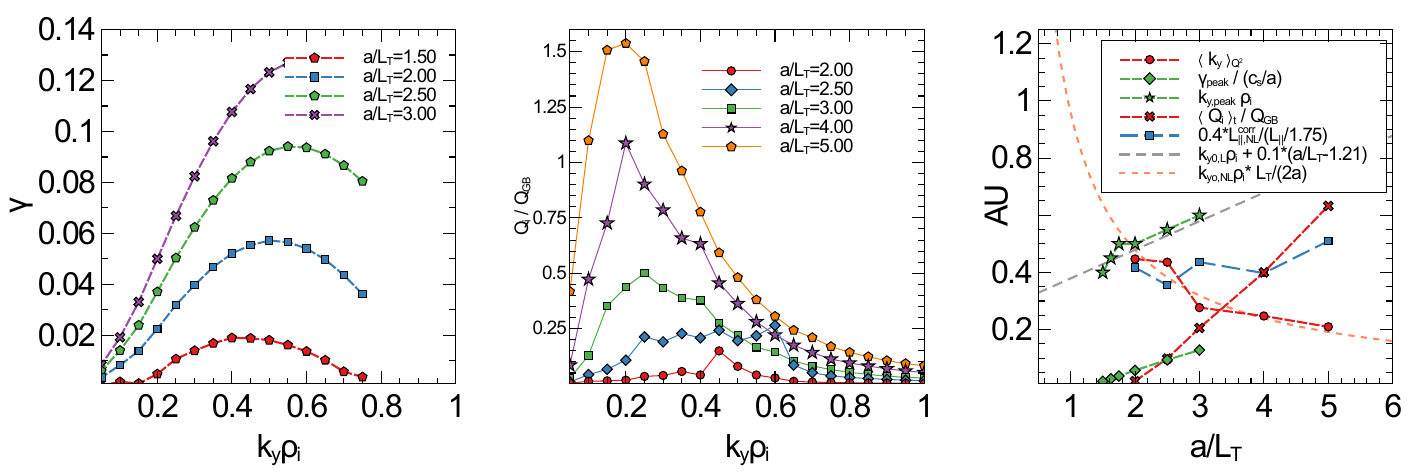}
    \caption{Linear and nonlinear ITG simulations of the CBC scanning over $a/L_{T}$ . Left: linear growth rates. Center: time-averaged heat flux spectra. Right: Peak linear growth rates, binormal wavenumbers at peak growth rates, time-averaged heat flux, binormal wavenumbers near peak heat flux, and nonlinear parallel correlation length. The two cases of the piecewise defined outer scale (expression \ref{eqn:kyscaling}) are shown with dashed curves.} 
    \label{fig:fig-alt2-alt5-cbc-2}
\end{figure}

\begin{figure}
    \centering
    \includegraphics[width=0.95\linewidth]{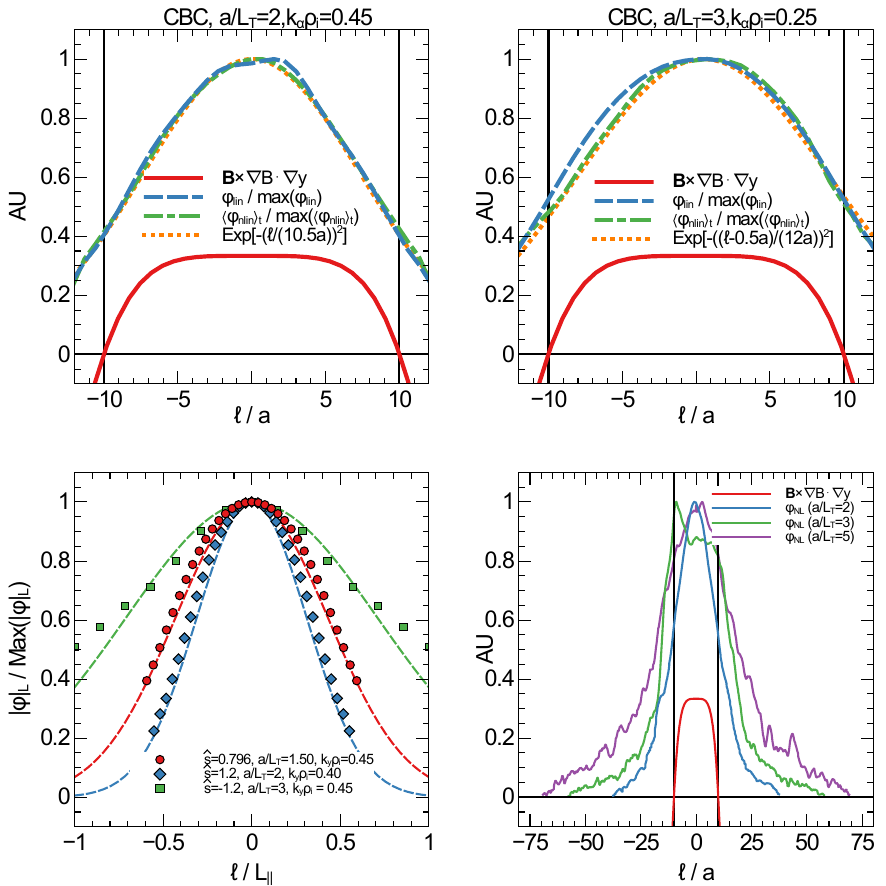}
    \caption{Electrostatic potential $|\vp|$ for the value of $k_{y}\rho_{i}$ with peak nonlinear heat flux or linear growth rate for various cases. Top left: at $a/L_{T}=2$, the early-time linearly growing mode and late time-averaged nonlinear potential at $k_{y}\rho_{i}=0.45$ are well-estimated via a gaussian fit centered around the region of bad curvature, with a width parameter close to half the parallel connection length $\Lpar$.  Right: at $a/L_{T}=2$, the mode $k_{y}\rho_{i}=0.25$ at the outer scale shows slightly different field line structure at early and late times. Bottom left: Field line structure taken from linear simulations somewhat above the nonlinear threshold of cases with different shear. Solid lines depict the mode envelope estimate for $\vp_{T}$ from expression \ref{eqn:modeenv} assuming $w_{0}=1.20$. Bottom right: ballooning space plots of $|\vp|$ along the field line and the bad curvature within the first drift well on the outboard. Correlation lengths (expression \ref{eqn:corrwidth}) are similar for all cases (see Fig. \ref{fig:fig-alt2-alt5-cbc-2}, right panel)} 
    \label{fig:fig-alt2-alt5-mode}
\end{figure}

Figure \ref{fig:fig-alt2-alt5-cbc-2} shows that near the extrapolated nonlinear threshold, at $a/L_{T}=2$, the mode with the peak linear growth rate coincides with the peak heat flux at the outer scale, at roughly $k_{y}\rho_{i}=0.45$ to $0.50$. The outer scale is measured by taking the average $\langle k_{y} \rangle_{Q^{2}}=  \int d k_{y} k_{y} \langle Q_{i}\rangle^{2}_{t} / \int d k_{y} \langle Q_{i}\rangle^{2}_{t}$ to pick out the wavenumber where the heat flux is strongly peaked. The structure along the field line of the electrostatic potential $|\vp|(\l)$, both taken at the early linear growth phase and averaged in time at the end of a nonlinear simulation (Figure \ref{fig:fig-alt2-alt5-mode}, left), shows essentially the same variation within the region of bad curvature, which is well-described by a Gaussian whose width is roughly half the width of the region, dubbed $\Lpar$. Thus for the CBC, near the nonlinear threshold when heat fluxes begin to increase linearly with $a/L_{T}$, there is a significant overlap in the region of bad curvature between the most unstable linear eigenmodes and the nonlinear fluctuations which produce the most heat flux, both in wavenumber space and in field-line structure. 

At higher gradients, such as $a/L_{T}=3$, the field-line structure of the modes with peak heat flux begin to show differences linearly and nonlinearly, while retaining a roughly Gaussian structure within the bad curvature drift well. Most notable is the shift of the peak of the heat flux spectrum to smaller values near $k_{y}\rho_{i}=0.25$, while the fastest growing linear modes are shifted up towards $k_{y}\rho_{i}=1$ (Fig. \ref{fig:fig-alt2-alt5-cbc-2}). \cite{Barnes2011}, \cite{Nies2026}, and \cite{adkins2026} showed that the result $(k_{y}\rho_{i})_{o} \sim \Lpar/L_{T}$ is observed for tokamak turbulence near the outer scale $(k_{y}\rho_{i})_{o}$ and argued that it was a consequence of critical balance, for which the nonlinear parallel streaming time, the nonlinear eddy time, and the diamagnetic linear drive time are coupled via causality arguments. In a typical local gyrokinetic simulation, temperature gradients are held fixed and the system cannot relax those gradients to achieve steady state. Instead, steady state can be approached above the critical gradient by nonlinearly modifying the ITG mode spectrum such that it no longer grows, or is damped, on average. In light of this, our hypothesis is that the nonlinear down-shift of $k_{y}$ is a consequence of marginal stability, as described below.

\subsection{Marginal stability}

At the linear threshold, marginal stability implies 
\begin{equation}
    \os_{0,L} \sim k_{y}\rho_{i} \frac{v_{T}}{L_{Tc,L}} \sim \o_{L} \sim \frac{v_{T}}{L_{||,L}}+\od \sim \frac{v_{T}}{L^{\text{corr}}_{||,L}}, \label{eqn:Lmarg}
\end{equation}
with parallel streaming (over the system scale $L_{\parallel,L}$) and the toroidal drift frequency $\od$ represented by two simple terms. $\o_{L0}=\o_{L,R}+i\gamma$ is the mode frequency with $\gamma \rightarrow 0^{+}$, and $a/L_{Tc,L}$ is the linear critical temperature gradient. In the last relation, the value $L^{\text{corr}}_{||,L}$ refers to the linear parallel correlation length associated with the critical gradient. Nonlinear marginal stability can be similarly described via a frequency up-shift \citep{Dimits2000},
\begin{equation}
    \langle \os_{0,NL} \rangle_{t} \sim \langle k_{y}\rho_{i} \rangle_{t} \frac{v_{T}}{L_{Tc,NL}} \sim \langle \o_{NL} \rangle_{t} \sim  \langle \o_{L} + \o_{E \times B} \rangle_{t} \sim \frac{v_{T}}{L_{\parallel,NL}^{\mathrm{corr}}}, \label{eqn:NLmarg}
\end{equation}
with $\o_{E \times B}$ representing a nonlinear $E \times B$ shearing frequency from interaction with fluctuations possessing a finite radial wavenumber. The notation $\langle \cdot \cdot \cdot \rangle_{t}$ refers to a time average in the late-time saturated state, while $\o_{NL}$ is the frequency of the nonlinear fluctuations.

Per our definition in expression \ref{eqn:NLmarg}, the nonlinear marginal state can consist of two qualitatively different cases. One is quiescent -- localized ITG modes are stabilized near the nonlinear critical gradient and the measured $Q_{i}$ is either zero (decaying in time for $a/L_{T}=2$, Fig. \ref{fig:fig-alt2-alt5-cbc}, right) or close to it and at most gently increases with $a/L_{T}$. There is no need to modify the mode wavenumber to enforce marginal stability because spontaneously generated modes efficiently suppress turbulence before it can grow too large. The second case is above this threshold, for which the dynamics tend to be more bursty (Fig. \ref{fig:fig-alt2-alt5-cbc}, right, at $a/L_{T}=3$), the linear and nonlinear fluctuations are localized to the bad curvature drift well (as presented in Fig. \ref{fig:fig-alt2-alt5-mode}), and there is a finite heat flux increasing more sharply with $a/L_{T}$. The heat flux in the bursty case is time-dependent, but nonetheless has an observable time average from which one infers saturation.

In the bursty regime, we can be confident, based on the results of \cite{Barnes2011,Nies2026}, and \cite{adkins2026}, that the outer scale of the heat flux varies as $L_{T}$, but a conceptual reference point for that scaling based off the drive relative to the nonlinear threshold would be ideal. A hypothetical scaling could take the form
\begin{equation}\label{eqn:kyscaling}
(k_{y}\rho_{i})_{o} \simeq
\begin{cases} 
    (k_{y}\rho_{i})_{o,L}\left(1+\frac{a}{L_{T}}-\frac{a}{L_{Tc,L}}\right) & \text{if} 
    \: L_{T} \geq L_{Tc,NL}, \\
  (k_{y}\rho_{i})_{o,L}\left(1+\frac{a}{L_{T,NL}}-\frac{a}{L_{Tc,L}}\right)\frac{L_{T}}{L_{Tc,NL}} & \text{if } L_{T} < L_{Tc,NL},
\end{cases}
\end{equation}
with $(k_{y}\rho_{i})_{o,L}$ the wavenumber of the mode at the linear critical gradient. The diamagnetic frequency at the outer scale $\os_{0,NL}=(k_{y}\rho_{i})_{o}v_{T}/L_{T}$ would then remain constant as the temperature gradient is increased above $a/L_{Tc,NL}$. Figure \ref{fig:fig-alt2-alt5-cbc-2} (right panel) shows that this piecewise definition roughly matches the behavior of the linear and nonlinear outer scales across the gradients $a/L_{T}=1.5$ to $a/L_{T}=5$ for the CBC. The relation (\ref{eqn:kyscaling}) is basically that found via critical balance [the replacement $(k_{y}\rho_{i})_{o,L}/L_{Tc,L} \rightarrow \text{const}/ L_{||}$ brings expression \ref{eqn:kyscaling} into alignment with the scalings from \cite{Barnes2011,Nies2026} and \cite{adkins2026}], yet it has not been assumed that the system is strongly driven (i.e. far from marginality). 

It may be the case that the growth rate of the fastest-growing linear modes at a particular gradient is a good indicator of how virulent the nonlinear transport will become. We say this even though earlier studies have shown that the HSX stellarator has large linear growth rates in units of $v_{T}/a$ \citep{Rewoldt2005}, yet not correspondingly larger nonlinear heat fluxes compared to other stellarators. The crux is that nonlinear interactions have not been taken into account, and the linear growth rate should not completely determine saturation. The importance of the linear growth rate [see also \cite{Calvo2026} for ITG transport with impurities] is inferred from the observation that the starting point for the outer scale at the nonlinear threshold appears to coincide with the peak linear growth rate. The split or bifurcation between the nonlinear and linear outer scales near $a/L_{T}=2$ in Fig. \ref{fig:fig-alt2-alt5-cbc-2} (right) is reminiscent of expression \ref{eqn:kyscaling} and could be viewed as a kind of Doppler shift, dictated by the difference in temperature gradient drive from the nonlinear threshold.

\subsection{Parallel correlation length}

According to the marginal stability description (\ref{eqn:NLmarg}) or the critical balance conjecture, the bursty cases share a common nonlinear parallel correlation length $L^{corr}_{\parallel,NL}$ implied by a constant $\os_{0,NL}$. \cite{adkins2026} found, in simulations of the NCSX stellarator, that below a certain gradient, $L_{\parallel}^{\mathrm{corr}}$ increases with $L_{T}$. Above that threshold, the nonlinear fluctuations lock onto a specific value which we call $L_{\parallel,NL}^{\mathrm{corr}}$. To see if similar behavior is also observed in the CBC, we compute the two-point parallel correlation function for a particular $k_{y}$,
\begin{equation}
    G(\ell, \ell^{\prime},k_{y},t) = \frac{\mathrm{Re} \sum_{k_{x}} \delta\phi_{\boldsymbol{k}_{\perp}}(\ell, t) \delta\phi_{\boldsymbol{k}_{\perp}}^{*}(\ell^{\prime}, t)}{\sqrt{ \sum_{k_{x}} \left| \delta\phi_{\boldsymbol{k}_{\perp}}(\ell, t) \right|^{2}} \sqrt{\sum_{k_{x}} \left| \delta\phi_{\boldsymbol{k}_{\perp}}(\ell^{\prime}, t) \right|^{2}}} \label{eqn:parrcorr},
\end{equation}
the effective width of that function,
\begin{equation}
    \Delta \ell(\ell) = \frac{2\int_{-\infty}^{\infty}\mathrm{d}\ell^{\prime}\>|\ell-\ell^{\prime}|\left|G(\ell, \ell^{\prime},(k_{y}\rho
    _{i})_{0})\right|}{\int_{-\infty}^{\infty}\mathrm{d}\ell^{\prime}\>\left|G(\ell, \ell^{\prime},(k_{y}\rho
    _{i})_{0})\right|}, \label{eqn:corrwidth}
\end{equation}
and the parallel correlation length
\begin{equation}
    L_{\parallel}^{\mathrm{corr}}(\ell) = \int_{\ell-\Delta \ell/2}^{\ell+\Delta \ell/2}\frac{\mathrm{d}\ell^{\prime}}{\left|\boldsymbol{b}\cdot\nabla \ell^{\prime}\right|}. \label{eqn:lparcorr}
\end{equation}
These expressions are identical to equations (35-37) in \cite{adkins2026} except that there is no sum over $k_{y}$ or time average. For the nonlinear CBC simulations, expression \ref{eqn:lparcorr} is evaluated at $\l=\l_{0}=0$, at $t=t_{end}$ at the end of the simulation, and $k_{y}=k_{yo}$ at the outer scale (peak heat flux) and find $L_{\parallel}^{\mathrm{corr}}$ at and above the nonlinear threshold is nearly constant and has a value of roughly $60\%$ of the width of the bad curvature region, $\Lpar$ (Fig. \ref{fig:fig-alt2-alt5-cbc}, right panel), similar to the width parameter $w \Lpar$ of the Gaussian used to fit the linear and nonlinear $|\vp|$ at $a/L_{T}=2$. 

The above results, along with those plotted in Fig. \ref{fig:fig-alt2-alt5-mode}, lead us to suspect that the fixed or "frozen-in" $L_{\parallel,NL}^{\mathrm{corr}}$ is linked to fast-growing ITG modes localizing in bad curvature regions. Such an idea is plausible from the perspective of linear physics and of saturation of turbulence via zonal flow shearing. Linearly, modes which localize in bad curvature are expected to be efficiently driven by the temperature gradient, and thus have large growth rates. Indeed, \cite{Zocco2018} observed a clear transition from more slowly growing, extended ITG modes to more localized, faster growing fluctuations in low-shear tokamaks and stellarators as the temperature gradient was increased. Consider also that the nonlinear interaction of ITG turbulence with modes possessing a finite radial wavenumber $k_{x}$ takes place over a finite region along the field line in ballooning space. As pointed out by \cite{Mora2020}, ITG modes which are more extended along the field line (via a larger value of a metric they call $\sigma$) tend to be more strongly suppressed by zonal flows in the various configurations of the W7-X stellarator. 

One can understand the bias towards more extended mode interaction by imagining computing the two-point correlation function between a mostly homogeneous zonal fluctuation and a linear ITG mode with finite extent along the field line. The more extended the ITG mode is, the stronger the correlation becomes. Hence the emergence of the bursty state above the nonlinear threshold may also be linked to localized ITG modes. In contrast, lower temperature gradient drive is marked by slow-growing modes with large parallel correlation lengths \citep{Zocco2018,Faber2015}, although this does not necessitate zero transport in steady state. 

\subsection{Transport above the nonlinear threshold}

Above the nonlinear threshold $a/L_{Tc,NL}$, even though the diamagnetic drive $\os_{0}$ for the most unstable modes is constant, increased transport at higher gradients is nonetheless expected because the effective perpendicular wavenumber of the mode, and thus the finite Larmor radius damping it experiences, is reduced in the marginal state. Viewed in real space coordinates, eddies with smaller $k_{y}\rho_{i}$ and thus larger binormal extent are expected to produce relatively more transport. In this picture, one thinks of the outer scale fluctuations as regulated by the nonlinearity but nonetheless retaining the character of the most unstable linear eigenmodes near the nonlinear threshold, originally at higher wavenumber $k_{y0}$. This may help explain why stellarator optimization strategies that targeted higher-$k_{y}$ modes by increasing FLR damping \citep{Roberg-Clark2023,Roberg-Clark2024}, rather than adhering to the standard mixing-length estimate $Q \simeq \gamma/\kperp^{2}$ based on the linear spectrum at a particular $a/L_{T}$, have had some success in reducing heat fluxes.

After a long digression, we now return to the issue of how to calculate scalar quantities based on spatially varying field line metrics. It seems clear that estimating the linear and nonlinear critical gradients will be aided by a notion of the parallel correlation length. In the following section we describe a way forward for these estimates and discuss which metrics we suspect are the most important for stability. The discussion starts with the linear critical gradient and rough estimates for growth rates at and above that gradient.

\section{Linear physics modeling}

\subsection{Averaging procedure}

With the results of the left panel in Fig. \ref{fig:fig-alt2-alt5-mode} as inspiration, a root-mean-squared (RMS) average is defined which reads
\begin{align}
    \overline{(\cdot \cdot \cdot)} = \left[ \frac{\int^{\l_{0}+\Lpar/2}_{\l_{0}-\Lpar/2} d\l (\cdot \cdot \cdot)^{2} \Theta(K_{dy}) \vp^{2}_{t}}{\int^{\l_{0}+\Lpar/2}_{\l_{0}-\Lpar/2} d\l \Theta(K_{dy}) \vp^{2}_{t}} \right]^{1/2}
\end{align}
with the drift curvature and parallel connection length defined via
\begin{align}
    K_{d(x,y)} = \frac{\mathbf{B}\times (a \bnabla B) \cdot \bnabla (x,y)}{B^{2}}, \\
    \Lpar = \int d\l \Theta(K_{dy})
\end{align}
respectively, with the $\l$ integral taken around a location $\l_{0}$ about which the drift well is centered. $x$ or $y$ refer to the normalized radial or binormal coordinates in local gyrokinetic simulations. We let the trial averaging window be
\begin{align}
    |\vp_{T}|^{2} = \vp_{t0}^{2} \exp{ \left[-\left(\frac{\l-\l_{0}}{w\Lpar}\right)^{2}\right]}, \\
    w = w_{0}  \left(\frac{|\bnabla y|^{2}(\l_{0})}{\text{Max}(|\bnabla y|^{2}\Theta(K_{dy}))} \right)^{0.5}, \label{eqn:modeenv}      
\end{align}
with the guess that electrostatic potentials for localized ITG modes are well-represented by Gaussian envelopes within the parallel correlation length of the mode, and $w_{0}$ is a constant, chosen to $1.20$ for comparison with the fastest growing linear modes observed for the shear scan shown in Figure \ref{fig:fig-alt2-alt5-mode} (bottom left). The guess has also been made, in the above formulas, that the basic parallel scale for the mode is the width of the bad curvature region, $\Lpar$, and that the mode envelope is modulated by magnetic shear, such that for large shear amplification factors, the mode average is heavily weighted towards the location $\l_{0}$, which is assumed to coincide with the minimum value of $|\bnabla y|$.

\subsection{Expressions for the critical gradient}

As a starting point for estimating the linear critical gradient of localized ITG modes, consider the formula of \citep{Jenko2001} in the flat density gradient limit, which reads 
\begin{equation}
       \frac{R}{L_{Tc}} = (1+\tau) \left( 1.33+1.91 \frac{\hat{s}}{q} \right). \label{eqn:Jenko}
\end{equation}
The two terms have analytically calculated precedents -- \cite{Romanelli1989} for the toroidal (first) term and \cite{Hahm1989a} for the parallel (second) term. The Jenko model uses local tokamak parameters (such as safety factor q and shear $\hat{s}=(r/q)dq/dr$). We also quote the analytic slab (zero curvature) ITG mode calculation of \cite{Kadomtsev1968} (see Appendix for further discussion), which reads
\begin{equation}
       \frac{a}{L_{Tc}} = \sqrt{2} \frac{\kpar}{k_{y}\rho_{i}} \sqrt{1+\tau} \: G(\tau,k_{y}) \simeq 3.65 \kpar a^{2} |\bnabla y|, \label{eqn:Kadomtsev}
\end{equation}
where $\kpar$ is a free parameter representing the parallel wavenumber of a slab ITG mode. For the last expression in eqn. (\ref{eqn:Kadomtsev}), the coefficient G is evaluated at the marginal perpendicular wavenumber $\kal_{0c}\rho_{i}\simeq0.96/|\bnabla \alpha|$, $\tau=1$ \citep{Plunk2014a,Roberg-Clark2021}, and the metric coefficient $\bnabla \alpha$ is assumed constant. Using the local coordinate $y$ versus $\alpha$ does not change the result here, since the factor $dy/d\alpha$ is present on both sides of the equation. Recent nonlinear simulations of optimized quasi-isodynamic stellarators suggested that the threshold for localized ITG modes could be close to (\ref{eqn:Kadomtsev}), with a similar coefficient $3.75$ instead of $3.63$, when the substitution $\kpar \rightarrow \pi/\Lpar$ is made, with $\Lpar$ the local width of a bad curvature well. That is to say, the usefulness of the Kadomtsev result may not be limited to pure slab ITG modes. We seek an interpolation formula between the curvature-dominated (Jenko with $q \rightarrow \infty$) and slab-dominated (Kadomtsev) limits, such that the threshold for a wide variety of equilibria can be captured. 

\subsection{Reinterpreting the field line metrics}
The curvature and parallel terms for a new critical gradient model are written in terms of scalar quantities obtained from the field line metrics. The term
\begin{equation}
    \kappa_{y} = 2.90 \overline{K_{dy}}
    \label{eqn:curvpart}
\end{equation}
represents curvature drive or damping and 
\begin{equation}
     \Lagr_{0} = 1.60 \pi \frac{a^{2}\overline{|\bnabla y|}}{\Lpar}
     \label{eqn:parpart}
\end{equation}
represents parallel damping. The coefficients have been chosen based on linear electrostatic gyrokinetic simulations in tokamak Miller geometry, to be explained shortly. (\ref{eqn:curvpart}) is a field-line averaged curvature akin to Jenko's $1.33/R$ term and (\ref{eqn:parpart}) is similar to the Kadomtsev result (\ref{eqn:Kadomtsev}), albeit with a noticeably smaller coefficient. 
\begin{figure}
    \centering
    \includegraphics[width=0.95\linewidth]{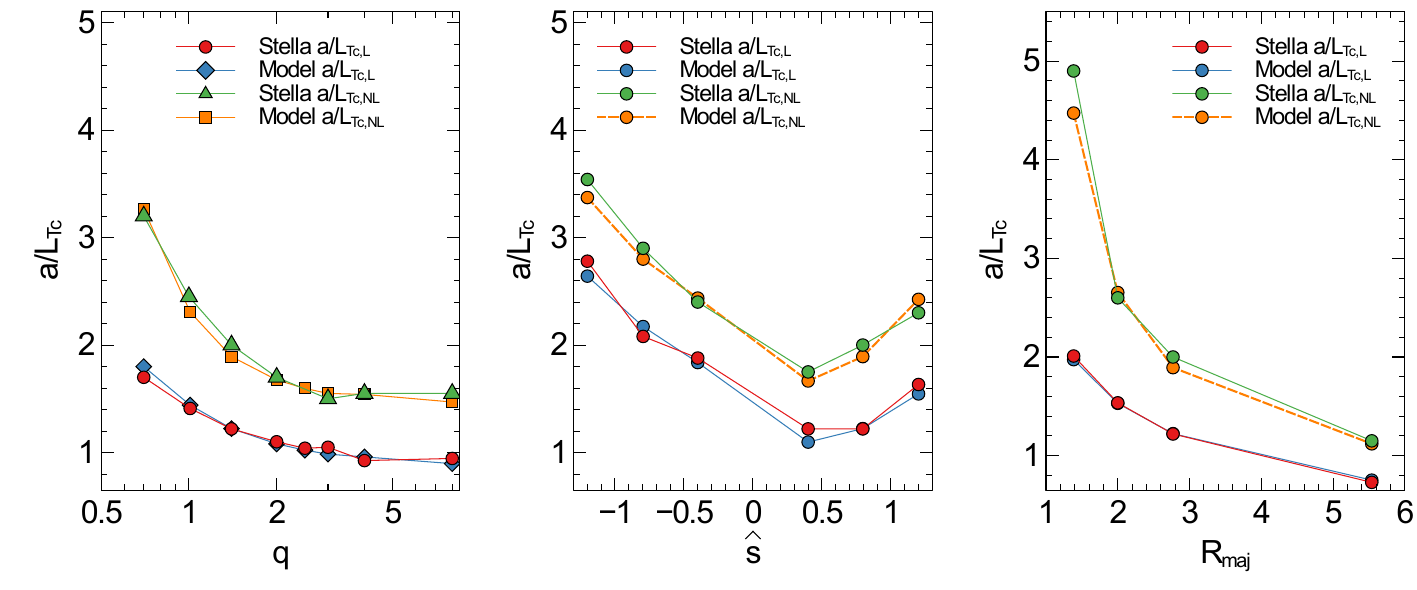}
    \caption{Scans in three Miller equilibrium parameters: safety factor q (left panel), shear $\hat{s}$ (center), and major radius $R_{maj}$ (and $R_{geo})$) [right], showing linear (expression \ref{eqn:cglin}) and nonlinear (\ref{eqn:cgnlin}) model estimates, compared with extrapolated thresholds from stella simulations. Lower curves: the linear threshold and its estimate from the model (eqn. \ref{eqn:cglin}). Upper curves: the same for the nonlinear threshold (eqn. \ref{eqn:cgnlin})} 
    \label{fig:cgs}
\end{figure}
The model, including curvature and parallel terms, should be able to estimate the critical gradient of Miller tokamak equilibria with strong negative shear. Historically, such negative shear cases have been difficult to handle - a term was used in \cite{Roberg-Clark2021} to attempt to bridge the gap between the standard (curvature-dominated) and more unusual parallel-dominated limits by estimating the ratio of good curvature outside the drift well to bad curvature inside the well. Here, to try to find better agreement for negative shear, we make the new choice to roughly double the size of parallel contribution (\ref{eqn:parpart}) when $\kappa_{y}$ is sufficiently weak, by defining the threshold function 
\begin{equation}
    H(p,\delta) = \frac{1}{2} (1+\tanh(2.5(p-\delta))) \label{eqn:tanh}
\end{equation}
with $p=a/b$ a ratio parameter and $\delta$ a cutoff, and writing the linear threshold for $\tau=1$ as 
\begin{align}
     \frac{a}{L_{Tc,L}}=\kappa_{y}+\Lagr \\ = 2.90 a \overline{K_{dy}} + 1.60 \pi \frac{a^{2}\overline{|\bnabla y|}}{\Lpar} \left(1+H\left({\frac{\pi}{\Lpar \overline{K_{dy}}}},1.10\right)\right), \label{eqn:cglin}
\end{align}
Figure \ref{fig:cgs} shows the comparison with three parameter scans in stella, with fitting done for the coefficients to match the data. Linear critical gradients (lower curves in the figures) were taken from simulations by calculating the linear growth rate $\gamma$ for the fastest growing mode at varying $a/L_{T}$ and extrapolating the gradient backwards (in $a/L_{T}$) to $\gamma=0$. Modes with very extended structure along the field line \citep{Zocco2018}, and/or growth rates that vary weakly with $a/L_{T}$ were excluded from the extrapolation. The trends produced by narrowing the parallel connection length (via changing shear or safety factor) are mimicked by the parallel term in the results of of Fig. \ref{fig:cgs} (left and center panels). Note that individual parameter scans about the CBC were performed, rather than a full exploration of the parameter space, in order to build understanding with a smaller number of variables and inform the development of the model. The trends of changing curvature drive and parallel connection length at lower or higher aspect ratio seem to be captured well by the model in the major radius scan (Fig. \ref{fig:cgs}, right panel). Now that the thresholds can be modeled, we proceed to estimating linear growth rates.

\subsection{Linear mode drive}
\begin{figure}
    \centering
    \includegraphics[width=0.95\linewidth]{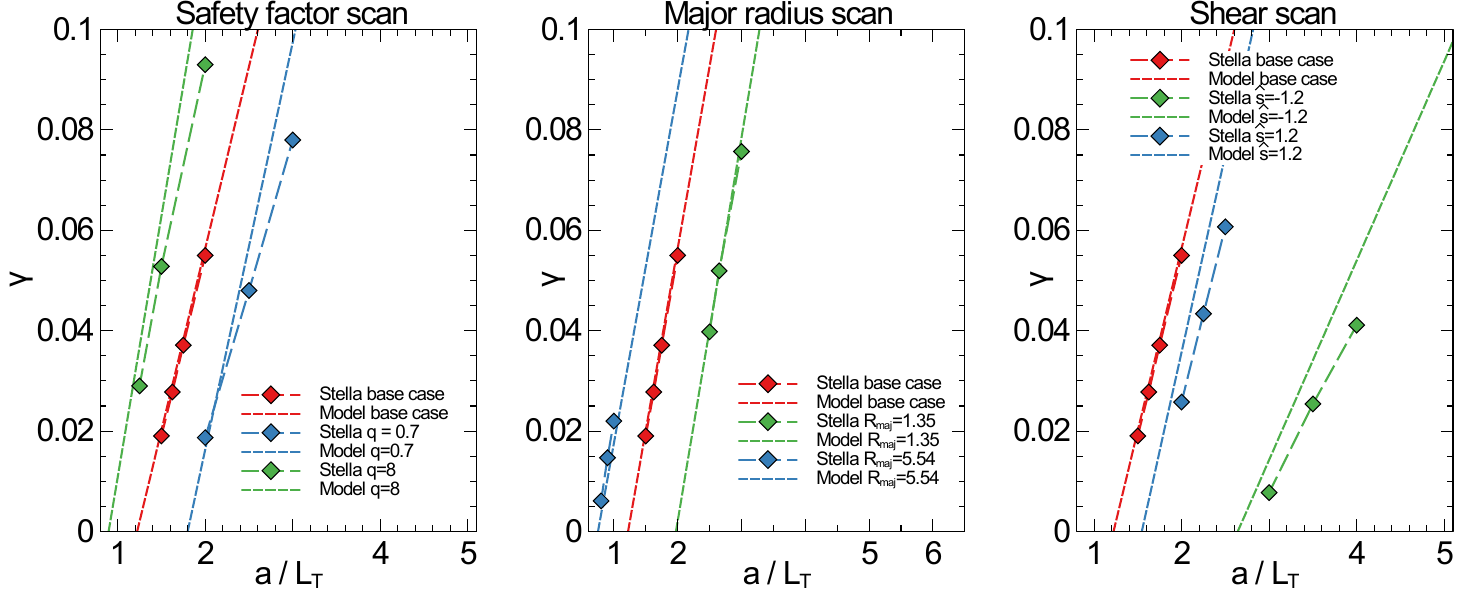}
    \caption{Same scans as in Fig. \ref{fig:cgs}, but with peak linear growth rates from stella plotted as a function of $a/L_{T}$, compared with the model values constructed from the expression below \ref{eqn:lindrive}. Extrapolation to the threshold, plotted in the lower curves of Fig. (\ref{fig:cgs}) was done using the first two data points above $\gamma=0$ in each case.} 
    \label{fig:lingrowth}
\end{figure}

While analytic results in slab or toroidal limits can predict linear ITG growth rates, $\gamma$ is here modeled directly after comparison with the data. One guess is that the mode drive increases with the width of the region of bad curvature $\Lpar$. After all, the temperature gradient drive is applied uniformly across the field line, so it is plausible that the growth rate should increase with $\Lpar$. Another guess is that there should be a piece proportional to $\kappa_{y}$, and a piece which is not, since there should be purely toroidal and purely slab limits. Finally, it is known generally that FLR damping has a stabilizing effect via rescaling the binormal wavenumber $k_{y}$ \citep{Roberg-Clark2024}. Let us then write 
\begin{equation}
     \frac{a}{c_{s}}\frac{\Delta \gamma}{\Delta \frac{a}{L_{T}}} = \frac{0.078}{a\overline{|\bnabla y|}} \left(\frac{\Lpar}{10a} \right)^{1/2} \left(1+0.58 \frac{a\kappa_{y}}{\Delta y / \Delta \alpha} \right), \label{eqn:lindrive}
\end{equation}
which is a model for the slope of the linear growth rate of the localized mode near and well above marginality. Figure \ref{fig:lingrowth} shows the extrapolation of this quantity via $\gamma=\Delta \gamma_{c}/\Delta (a/L_{T})\times(a/L_{T}-a/L_{Tc,L})\Theta(a/L_{T}-a/L_{Tc,L})$, which, near the threshold, has generally good agreement between the slopes of the model and the linear growth rate. 

\section{Nonlinear modeling}

\subsection{Critical gradients}

The nonlinear critical gradient is estimated by adding a nonlinear piece to the model (\ref{eqn:cglin}). Keeping to the notion that the relevant threshold is that of localized ITG modes that produce ``stiff'' transport above the threshold (section 2), one tries to find the localized mode threshold, rather than the absolute threshold of transport in nonlinear ITG simulations. The threshold is again found by extrapolation, this time using nonlinear heat flux. Some trends for the nonlinear threshold emerge, which one can interpret from the upper curves in Fig. (\ref{fig:cgs}). The case with halved major radius ($R_{maj}=1.35$) experiences a large nonlinear up-shift to $a/L_{T} \simeq 5.00$. On the other hand, the cases with large shear of either sign see moderate increases more on par with the cyclone base case.
\begin{figure}
    \centering
    \includegraphics[width=0.95\linewidth]{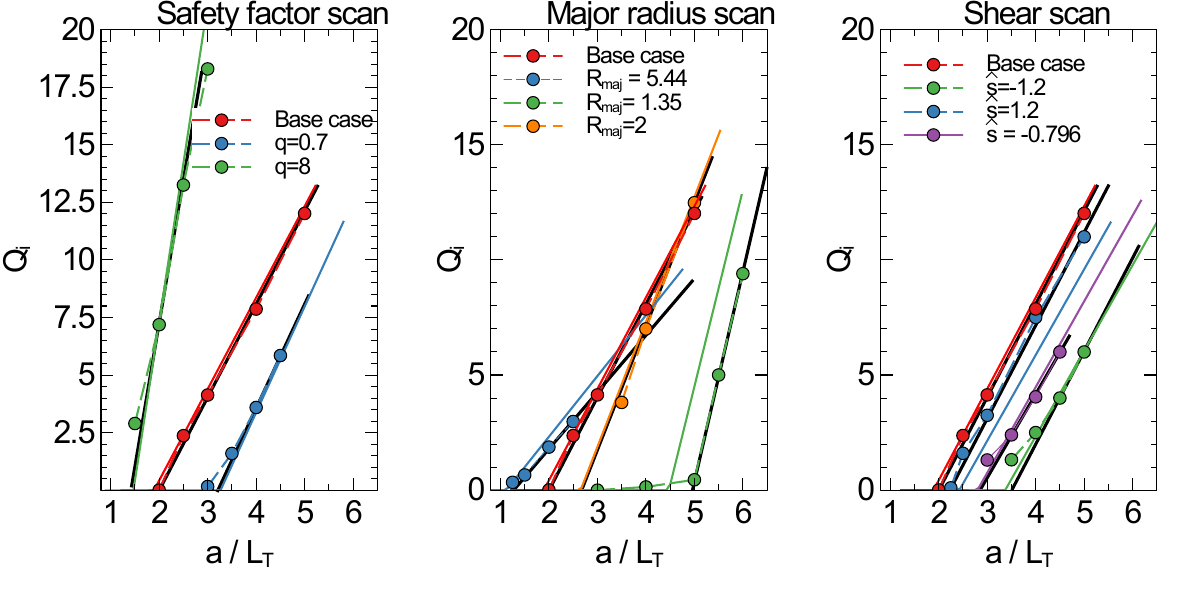}
    \caption{Examples of nonlinear heat fluxes calculated from stella using extremal values from the three parameter scans as in Figs. (\ref{fig:cgs}) and (\ref{fig:lingrowth}), compared with model predictions from expression (\ref{eqn:finalQ}). Symbols connected by dashed lines show the data from stella, solid black lines show the extrapolation down to the horizontal axis, and the thinner colored lines show the model result, which also contains the nonlinear threshold (\ref{eqn:cgnlin}).} 
    \label{fig:q-examples}
\end{figure}
The trends for the q scan largely mimic the linear case, in that there appears to be a curvature-related term in the large $q$ limit roughly of the size $0.6$ seen in Fig. (\ref{fig:cgs}). To model this result at large $q$, we write a first term $D_{1} \propto \kappa_{y}$. Towards smaller $q$, larger critical gradients are interpreted as an additional up-shift 
(exceeding $D_{1}$) that suggests a second term in the model, $D_{2}$, which appears to scale inversely with $\Lpar$. That would align with the $R_{maj}=1.35$ case, with a fairly short $\Lpar=8.3a$ that sees the up-shift of roughly $3.00$. That said, the negative shear cases are unlikely to benefit from such a term since they see a modest nonlinear up-shift of about $0.5$, despite having very short parallel connection lengths. To get agreement with the data, we propose that $D_{2}$ is limited to more strongly toroidal cases via the threshold $H\left(\Lpar \overline{K_{dy}}/\pi,0.80\right)$, and that $D_{2}$ benefits from larger toroidal curvature and smaller connection lengths. With these considerations and some additional tweaks to match trends, the nonlinear threshold is written
\begin{align}
     \frac{a}{L_{Tc,NL}}=\frac{a}{L_{Tc,L}} + D_{1,NL} + D_{2,NL}, \\
     D_{1,NL} = 0.90 w^{0.25} (a\kappa_{y}) \\
     D_{2,NL} = \left(\frac{10a^{2}\kappa_{y}}{\Lpar}\right)^{3}H\left({\frac{\Lpar \overline{K_{dy}}}{\pi}},0.85\right), \label{eqn:cgnlin}
\end{align}
where the factor $w^{0.25}$ in $D_{1}$ is mostly there to curb the prediction in cases with large positive shear (for which both $K_{dy}$ and $|\bnabla y|$ increase significantly along the field line).

\subsection{Heat Fluxes}

With models for linear and nonlinear thresholds, as well as linear drive, the heat flux can be modeled by adding a stiffness parameter $\Delta Q/\Delta \frac{a}{L_{T}}$, writing
\begin{equation}
    \frac{\Delta Q}{\Delta \frac{a}{L_{T}}} = \frac{1}{0.078} \frac{\Delta \gamma_{c}}{\Delta \frac{a}{L_{T}}}\left(\frac{w^{2}\Lpar}{10a} \right)^{1/2}  \frac{F_{xy}}{\overline{B}} (D_{1,Q}+D_{2,Q}), \label{eqn:qslope}
\end{equation}
with the perpendicular gradient factor $F_{xy}$ defined via
\begin{align}
    F_{xy} = \frac{\overline{|\bnabla x|}}{\overline{|\bnabla y|}}, \label{eqn:Fx}
\end{align}
and the two terms $D_{1,Q}$ and $D_{2,Q}$ via
\begin{align}
    D_{1,Q} = 9.09 (a\kappa_{y})^{1.25} \text{Max}\left\{ \frac{\overline{K_{dx}}}{0.4\overline{K_{dy}}},1 \right\} , \\
    D_{2,Q} = 2.48 \frac{L_{||2}}{L_{||}} H\left( \frac{\pi}{\Lpar\overline{K_{dy}}},1.50\right).
\end{align}
\begin{figure}
    \centering
    \includegraphics[width=0.45\linewidth]{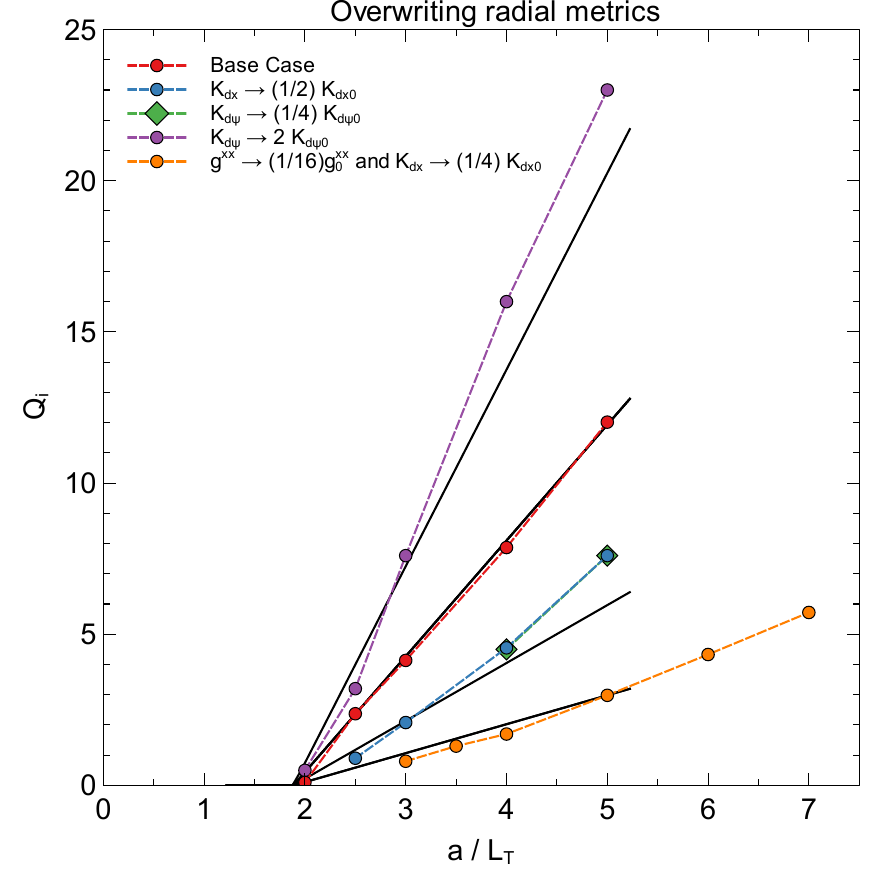}
    \caption{Modified CBC geometry in stella used to estimate basic dependence of the saturated heat flux on the radial quantities $|\bnabla x|$ and $K_{dx}$. While straight lines may not be the best fit to all the data, the trends seem to be captured in the model equation (\ref{eqn:finalQ}) [solid black lines].} 
    \label{fig:qonlyx}
\end{figure}
Our rationale for expression \ref{eqn:qslope} is as follows. Linear scaling with the slope of the growth rate for the localized ITG mode (expression \ref{eqn:lindrive}) is assumed, following the discussion in section 2 regarding the fastest growing linear modes near marginality. Note that the small coefficient $0.078$ cancels out with the same factor in the growth rate in expression \ref{eqn:qslope}. Data analysis of stellarator heat fluxes \citep{Landreman2025} suggests a practical answer for the stiffness should depend to a large degree on $|\bnabla x|$ \citep{Mynick2010,Xanthopoulos2014a,Goodman2024}, as well as geodesic curvature, presumably via the factor $K_{dx}$ \citep{Landreman2025}. To formulate the dependence of expression \ref{eqn:qslope} on $|\bnabla x|$ on $K_{dx}$, we ran nonlinear simulations in stella for which $K_{dx}$ and $|\bnabla x|$ are overwritten by hand, scaled by constant factors. This produces the heat flux data in Fig. (\ref{fig:qonlyx}). A notable trend is that above some value of $K_{dx}$, the heat flux seems to scale linearly with $K_{dx}$, while below this value, say $K_{dx,crit}$, virtually no change is observed. The threshold is attributed to a switching between regimes where either the radial or binormal wavenumber are dominant, controlled by the relative strength of $K_{dx}$ and $K_{dy}$, such that the threshold could be $K_{dx,crit} \sim K_{dy}$. The choice $K_{dx,crit} = 0.425 \overline{K_{dy}}$ works reasonably well to match the data. With regards to $|\bnabla x|$, a linear scaling roughly matches all the cases for which it is directly overwritten. 

$D_{2,Q}$ is analogous to the parallel term in \ref{eqn:cglin}, in that it only contributes for cases with relatively weak bad curvature. The factor $L_{||2}$ in the term $D_{2,Q}$ was devised to reflect the fact that the negative shear cases show much broader mode widths that extend into the region of good curvature (Fig. \ref{fig:fig-alt2-alt5-mode}, bottom left). In those cases, $L_{||2}=\int d\l \Theta(\int_{\l_{0}}^{l} d\lp K_{dy}(\lp) )$, such that the parallel correlation length is extended out as far as the average curvature remains of ``bad'' sign. This brings the results into alignment with the substantial heat fluxes still observed in the simulations for negative shear.

The model heat flux is then written as 
\begin{equation}
  M_{Q} = \frac{\Delta Q}{\Delta \frac{a}{L_{T}}} \left(\frac{a}{L_{T}}-\frac{a}{L_{Tc,NL}} \right) \Theta \left(\frac{a}{L_{T}}-\frac{a}{L_{Tc,NL}} \right) \label{eqn:finalQ},
\end{equation}
combining the linear threshold (\ref{eqn:cglin}) with the nonlinear up-shift (\ref{eqn:cgnlin}), the slope of the peak linear growth rate at marginality (\ref{eqn:lindrive}), and the other stiffness factors in (\ref{eqn:qslope}).
Results from this model are plotted as lines in Figs. (\ref{fig:q-examples}) and (\ref{fig:qonlyx}) showing good agreement, with some discrepancies between the simulated and modeled nonlinear thresholds resulting in constant shifts between the curves.

\section{Discussion}

In light of the model expression \ref{eqn:finalQ}, one might consider redefining the temperature gradient as $a/L_{T,\text{eff}}=F_{xy}(a/L_{T})$, where the known gyro-Bohm factor of $\bnabla x$ \citep{Angelino2009,Stroteich2022} rescales the temperature gradient. Similarly, $\bnabla y$ rescales the diamagnetic drive for the ITG mode via $k_{y}\rho_{i} \sim 1/|\bnabla y|$, as dictated through FLR damping \citep{Roberg-Clark2024}. In a real equilibrium at fixed magnetic field $\mathbf{B}$, modifying $\bnabla x$ and $\bnabla y$ is expected to cause changes through the relation $\mathbf{B} = \bnabla \psi \times \bnabla \alpha$, or, roughly, $|\bnabla \psi| \sim B/|\bnabla \alpha|$. Thus the observed dependence of the model $Q$ on $|\bnabla x||\bnabla y|^{-2}$ may be in line with the scaling $|\bnabla x|^{3}$ in \cite{Landreman2025}, provided that we take the non-secular component of $\bnabla y$. The decoupling of global magnetic shear from the local value of $\bnabla x$ at the outboard midplane may be why $\bnabla y$ is not as strongly correlated with heat fluxes as $\bnabla x$ for large temperature gradients in stellarators \citep{Landreman2025}.

The stiffness scaling (expression \ref{eqn:qslope}) has the same linear dependence on the parallel length scale as found by \cite{Nies2026}, provided that it coincides with the parallel correlation length $L^{\text{corr}}_{\parallel}$ of the mode. Taking $L^{\text{corr}}_{\parallel}=w\Lpar$ establishes the correspondence. \cite{Nies2026} invoke toroidal secondary modes, in the limit of $k_{x}\rho_{i} \gg k_{y}\rho_{i}$, to explain saturation, and the case of $K_{dx} > K_{dx,crit} = 0.425 \overline{K_{dy}}$ in our model may align with this limit. Taking $K_{dx}<K_{dx,crit}$, the curvature dependence of $D_{1,Q}$ becomes notably stronger, which we expect in an ordering for which $k_{x}<<k_{y}$. The seemingly not-linear shapes of the curves in the reduced-$K_{dx}$ cases in Fig. (\ref{fig:qonlyx}) may point towards the cubic $a/L_{T}$ scaling of \cite{Barnes2011} and \cite{adkins2026}. Nonetheless, a linear model seems to work reasonably well for our purposes near the threshold. Sensitivity to geodesic curvature, to which the radial drift $K_{dx}$ is proportional, is in line with earlier numerical results \citep{Xanthopoulos2011,Nakata2022} and the recent stellarator simulations \citep{Landreman2025}, showing a favorable scaling of heat fluxes when geodesic curvature is reduced.

A stronger dependence on binormal curvature $K_{dy}$ in \ref{eqn:finalQ} than in the stellarator data of \cite{Landreman2025} is apparently observed. This is to be expected since stellarators tend to have a much weaker drift curvature relative to the width of the bad curvature region than in tokamaks. That said, one might expect contributions from the term $D_{1,Q}$ in stellarators to play a role, with the window of averaging (expression \ref{eqn:modeenv}) suitably defined. Taking the limit of $K_{dy} \rightarrow 0$ in expression (\ref{eqn:finalQ}) yields slab-like linear critical gradients via expression (\ref{eqn:cglin}) and no nonlinear up-shift from (\ref{eqn:cgnlin}), which may support the observation that the nonlinear up-shift is notably weak in stellarators \citep{Zocco2022}, which tend to skew towards the limit $\overline{K_{dy}} \Lpar \lesssim 1$. In zero curvature cases parallel length scale could be redefined as something other than the width of the bad curvature region, as perhaps that defined by magnetic shear. The term that persists for zero curvature, $D_{2,Q}$, makes a large contribution in this limit and is mostly tuned to fit the cases having strong negative shear.

Regarding comparison with mixing-length estimates, the overall heat flux coefficient in \ref{eqn:finalQ} looks more like a product $\gamma k_{y}k_{x}$ than the expected $\gamma/k_{\perp}^{2}$, where $k_{y}$ and $k_{x}$ are thought of as fixed by the geometry at the nonlinear threshold and $\gamma$ is a linearly increasing function of $a/L_{T}$. This linearly increasing behavior is found in the CBC by tracking the modes that start with $k_{y}\rho_{i} \simeq 0.45$ at the linear critical gradient, rather than focusing on ITG modes with very short perpendicular wavelength.

\subsection{Caveats}

We have not tried to find a minimal or unique description of the gyrokinetic data in producing expression \ref{eqn:finalQ}. Rather, using a limited set of tokamak gyrokinetic simulations (mostly from the CBC) and some knowledge of the important metric coefficients entering the gyrokinetic equation, we have found a combination of factors, with some seen in asymptotic scaling laws \citep{Nies2026} and data-driven analysis \citep{Landreman2025}, that fit the current data set. We do not expect the model, or the particular guess as to the behavior of the outer scale (expression \ref{eqn:kyscaling}) to be as accurate outside of this set, but emphasize that the model can be extended and improved upon with more data and may capture important trends. The model touches on aspects of saturation that may be useful for improved quasilinear modeling (via correspondence between linear and nonlinear eigenmode structure), and a rapid guess for heat flux in a particular geometry would be useful for transport modeling and equilibrium optimization. Given the recent proliferation of fast gyrokinetic codes generated with the help of artificial intelligence models, we expect to soon be able to benchmark the model with larger data sets and to extend it to apply to the more complicated geometry of stellarators, for which the nonlinear parallel correlation length is expected to be more difficult to estimate \citep{adkins2026}.

It should also be noted that the model neglects transport in the quiescent regime near the nonlinear threshold \citep{Pueschel2021,Terry2021,Li2023}. The model could have a finite heat flux added below the nonlinear threshold which takes into account the inefficiency of zonal flows in completely suppressing turbulence, producing the characteristic gentle increase in heat flux seen in some tokamaks (e.g. the negative shear cases in Fig. \ref{fig:q-examples}) and many stellarators. Any dependence of zonal flow activity on non-omnigenous geometry with net radial drifts (such as real stellarators) \citep{Mishchenko2008,Plunk2024} has not been studied here, nor has any possible dependence of zonal flow saturation on collisionality been explored. Kinetic electron effects have also been neglected, which are known to significantly increase linear growth rates \citep{Costello2025} and saturated heat fluxes in stellarators \citep{Proll2022,Roberg-Clark2026}. These topics also remain to be explored in future work.

\section{Acknowledgments}

We would like to thank G. Acton, E. Rodriguez, A Zocco, P. Helander, W. Sengupta, M. Landreman, and E. Paul for very helpful discussions in the preparation of this preliminary manuscript.

\section{Appendices}

\subsection{Threshold in the pure slab limit and weak curvature limits}

Let us consider the spatially constant limit of the linear ITG dispersion relation including a weak drift curvature, which reads

\begin{equation}
 I=\frac{2}{\sqrt{\pi}} \int^{\infty}_{-\infty} d\vpar  \int^{\infty}_{0} d\vperp \vperp \frac{\omega - \os_{0}(v^{2}-3/2)}{\o - \kpar \vpar - \od (\vpar^2+\vperp^{2}/2)} J_{0}^{2}e^{-v^{2}} =1+\tau\label{eqn:slabcurvdisp}.
\end{equation}

\subsubsection{Slab threshold}

We take limiting case of zero curvature and a spatially constant $\kperp \rho_{i}$ in \ref{eqn:slabcurvdisp}, as well as no density gradient. The critical gradient can be found analytically \citep{Kadomtsev1968,Plunk2014a,Roberg-Clark2021} by requiring $\Im[I]=0$ when $\gamma \rightarrow 0^{+}$, which sets $\o$ and ensures that $\os_{0}$ is real. The condition $\Im[I]=0$ is satisfied in the limit $1/(\o-\kpar \vpar)\rightarrow (\pi/\o) \delta(\vpar - \o/\kpar)$. As done in previous works, we find the critical $\kal$ which minimizes the linear threshold $a/L_{Tc} = \os_{0}/\kal_{0}$. After integrating in $\vpar$ and $\vperp$, this yields the Kadomtsev result (repeated from equation \ref{eqn:Kadomtsev} for ease of viewing),
\begin{equation}
       \frac{1}{L_{Tc}} = \sqrt{2} \frac{\kpar}{\kal\rho_{i}} \sqrt{1+\tau} \: G(\tau,\kal) \simeq 3.65 \kpar a |\bnabla \alpha|, \label{eqn:Kadomtsevappendix}
\end{equation}
with $G$ some function, and the coefficient in the final expression is evaluated at the critical $\kal_{0c}\rho_{i}\simeq0.96/|\bnabla \alpha|$ and $\tau=1$ \citep{Roberg-Clark2021}. Thus the mode extracts as much energy as it can from the temperature gradient by raising $\kal$ until it encounters a "cap" from FLR damping, effectively at $\kal \rho_{i}=1$.

\subsubsection{Weak curvature}

Retaining the drift curvature and expanding the resonant denominator in the small parameter $K_{d\alpha}/\kpar \ll 1$, we repeat the exercise and obtain another analytic expression which can be simply modeled (see Fig. \ref{fig:cgplots}, right panel) as

\begin{equation}
  \frac{a}{L_{Tc}}\simeq 3.65 (\kpar a) |a \bnabla \alpha| +0.6 \frac{a}{\Reff},  
  \label{eqn:curvmodel}
\end{equation}

\subsubsection{Small Larmor radius model}

\begin{figure}
    \centering
    \includegraphics[width=0.9\linewidth]{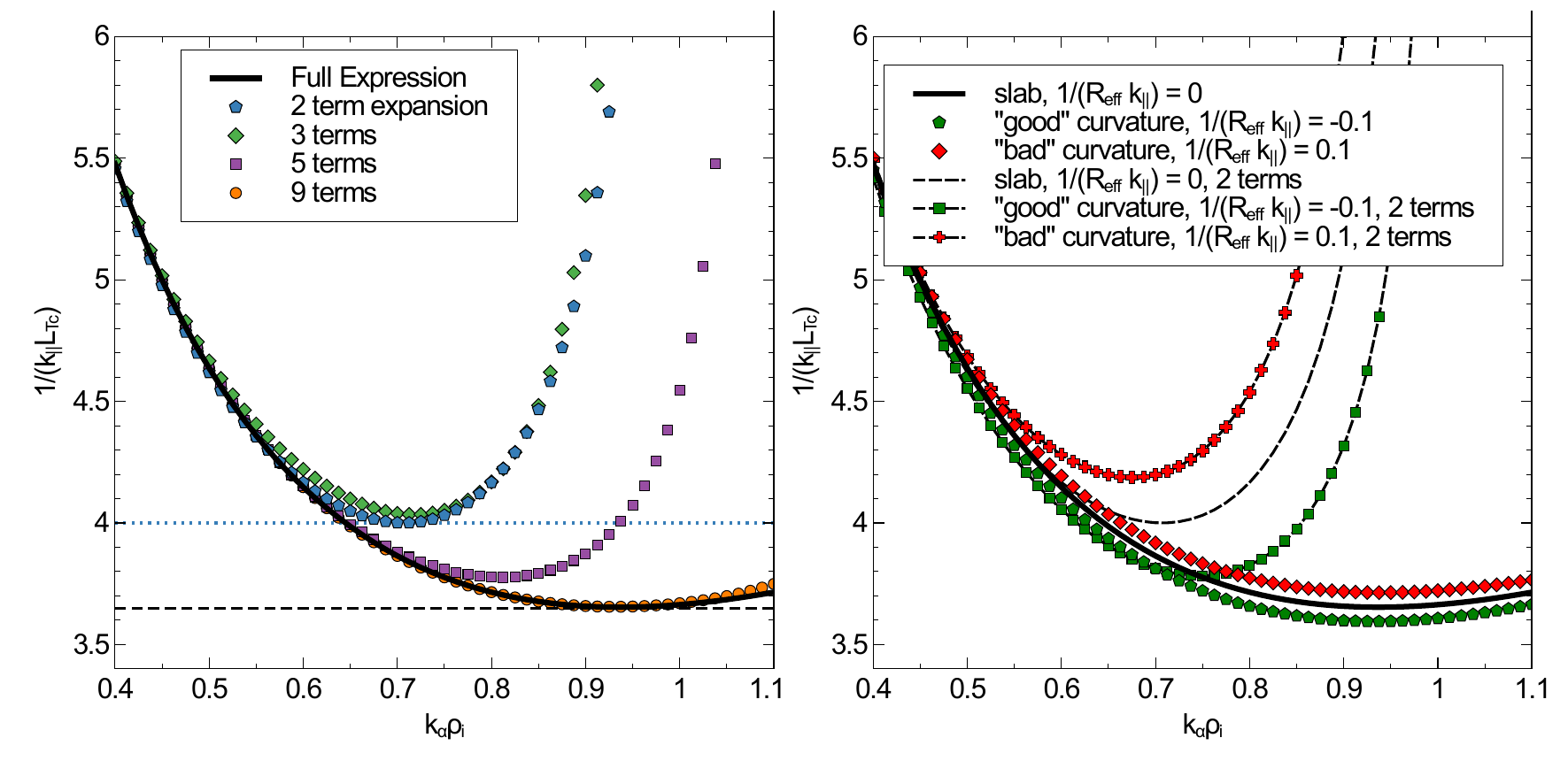}
    \caption{Solutions for threshold temperature gradients, normalized to the parallel wavenumber $\kpar$, as a function of $\kal \rho_{i}$, for the primary ITG mode with ($k_{\psi}=0)$. All solutions assume $a|\bnabla \alpha|=1$ and no density gradient. (Left) The slab ITG mode ($\od=0,\:J_{0}$ constant in $\l$) with no approximations [solid curve, (\ref{eqn:Kadomtsev})] and with a series of terms from the small Larmor radius expansion (\ref{eqn:BesselTaylor}). The minimum threshold of 3.65 for (\ref{eqn:Kadomtsev}) is plotted as a dashed line, and that for the 2-term expansion (\ref{eqn:cgeta}) as a dotted line, showing agreement within $10\%$. (Right) The effect of small, finite drift curvature on the critical gradient in the solution of (\ref{eqn:slabcurvdisp}), motivating the simplified model (\ref{eqn:curvmodel}). Overlaid are the solutions keeping 2 terms in the small Larmor radius expansion.} 
    \label{fig:cgplots}
\end{figure}

To simplify the $\vperp$ integrals in the quasineutrality condition, one might take a small-Larmor radius expansion,
\begin{equation}
    J_{0}(\sqrt{2}\kperp\rho_{i})\simeq1-\frac{1}{2}\kperp^{2}\rho^{2}_{i}+\frac{1}{64}\kperp^{4}\rho^{4}_{i}- \cdot \cdot \cdot. \label{eqn:BesselTaylor}
\end{equation}
We compare the Kadomtsev result (\ref{eqn:Kadomtsev}) with the Taylor expanded form (\ref{eqn:BesselTaylor}) to show that with enough terms included, the critical gradient behavior is well-captured by the expanded form. Fig. 2 shows that retaining $\kperp \vperp$ to second order already produces a threshold within $10\%$ of the correct answer (\ref{eqn:Kadomtsev}), up to a coefficient of $4$ from 3.65, albeit with a notable shift in the critical $\kal$ down to $\kal \rho_{i} = 1/\sqrt{2}$. Keeping nine terms in the expansion, we see that finally the $10\%$ gap is closed and the critical $\kal$ is in close agreement. Applying the two term expansion to (\ref{eqn:slabcurvdisp}) as plotted on the right-hand side of Fig. \ref{fig:cgplots}, we find qualitatively similar results, albeit with exaggerated differences, for the thresholds of the slab and finite-curvature cases. 

Repeating the Kadomtsev calculation for no density gradient, keeping the quadratic $\kperp$ term, and finding the point where $d(a/L_{T})/d(\kal_{0}\rho_{i})=0$, we obtain
\begin{equation}
   k_{\alpha0}\rho_{i} = \frac{M(\tau)}{\sqrt{2}(a|\bnabla \alpha|)} \simeq \frac{1}{\sqrt{2} (a|\bnabla \alpha|)}, \label{eqn:ka0flr}
\end{equation}
where $M(\tau=1)=1$ and $M(\tau)$ varies slowly around $\tau=1$. Including finite $\eta$ complicates the solution of the critical $k_{\alpha0}$, but a satisfying result can be obtained by again choosing (\ref{eqn:ka0flr}) and assuming $M(\tau) \simeq \tau \simeq 1$, so that the critical temperature gradient becomes
\begin{equation}
    \frac{1}{L_{Tc}} \simeq 4 \kpar a|\bnabla \alpha|\frac{\sqrt{\frac{1}{3}\left(\frac{1}{2}+\tau \right)(1+\tau)}}{ \sqrt{\frac{1}{\eta}\left(\eta-\frac{2}{3} \right)}}.
    \label{eqn:cgeta}
\end{equation}
%while the value of $\o$ for $\gamma \rightarrow 0^{+}$ reads
%\begin{equation}
%    \o_{c}= \frac{\kpar^{2} v^{2}_{T}}{2 \os_{0}}\left[1+\sqrt{1+ \frac{6}{\eta} \left(\eta-\frac{2}{3}\right) \left(\frac{\os_{0}}{\kpar v_{T}}\right)^{2}}\right] .\label{eqn:omegac}
%\end{equation}
From the denominator of (\ref{eqn:cgeta}), we find, perhaps coincidentally, the standard threshold of $\eta=2/3$ from \cite{Biglari1989a} for ITG instability.

\bibliographystyle{jpp}
\bibliography{library.bib}

\end{document}